\documentclass[pdflatex,iicol,sn-nature]{sn-jnl}

\usepackage{graphicx}%
\usepackage{multirow}%
\usepackage{amsmath,amssymb,amsfonts}%
\usepackage{amsthm}%
\usepackage{mathrsfs}%
\usepackage[title]{appendix}%
\usepackage{xcolor}%
\usepackage{textcomp}%
\usepackage{manyfoot}%
\usepackage{booktabs}%
\usepackage{algorithm}%
\usepackage{algorithmicx}%
\usepackage{algpseudocode}%
\usepackage{listings}%

\begin{document}

\title[Addressing Radiation Protection in the Commercial Space Era]{Addressing Radiation Protection in the Commercial Space Era}



\author*[1,2]{\fnm{Nicholas N.} \sur{Stoffle}}\email{nstoffle@tamu.edu}
\author[1]{\fnm{Roger A.} \sur{Gard}}%
\author[1]{\fnm{Ted} \sur{Duchesne}}%
\author[1]{\fnm{Michael F.} \sur{Harrison}}%
\author[1,3]{\fnm{Ben W.} \sur{McGee}}%

\affil*[1]{\orgdiv{Human Health, Performance, and Operations Dept.}, \orgname{Axiom Space Inc.}, \city{Houston}, \state{TX}}
\affil[2]{Present address: \orgdiv{Aerospace, Austere, \& Military Medicine Program}, \orgname{Texas A\&M}, \city{College Station}, \state{TX}}
\affil[3]{Present address: \orgname{Remote Sensing Laboratory}, \city{Joint Base Andrews}, \state{MD}}



\abstract{
Protection of astronaut crew members from the effects of space radiation is not a novel issue; however, the changing landscape of commercial space regulation presents an increased need for commercial space providers to prepare a robust approach for radiation environment monitoring, crew exposure tracking, and space radiation protection. As a wider swath of the population gains access to space travel, the ‘healthy-astronaut’ assumption with respect to risks of living and working in space becomes less valid and impacts to long term health of both professional and customer astronaut crew members will require continual re-evaluation. It is imperative that ionizing radiation analysis, monitoring, and protection approaches are included consistently throughout design and operations to adequately safeguard spaceflight crews. Additionally, payload operations will be fundamental within the commercial space paradigm, and a robust radiation monitoring and modeling program will also factor into spaceflight customer outcomes.\\

The space radiation environment includes a wide range of ions and energies and is highly dynamic, but the associated mission risks can be minimized by understanding the environment and including monitoring and mitigation strategies into the vehicle design. Iterative design inputs, preflight evaluations, and in-mission environment monitoring will enable commercial missions to remain within safety margins to meet proposed and future regulatory guidelines while also satisfying the needs of spaceflight customers. Real-time mission operations will play a critical role in ensuring crew exposures remain As-Low-As-Reasonably-Achievable (ALARA) and in responding to space weather events affecting crew or mission objectives. Here we discuss commercial needs for space radiation monitoring and protection approaches and present a general methodology for vehicle shielding evaluation with relevant mission design considerations that can be applied both to human protection and to hardware and payload design.
}


\maketitle

\clearpage
\section{Commercial Space and Radiation Protection}
Commercial spaceflight is a burgeoning frontier with a broad scope of endeavors, including satellite assets, launch services, lunar vehicles, and the development of private space stations. All of these are impacted by the space radiation environment in one way or another, though there are significant differences in the radiation quantities and energy ranges of interest depending on the application.  

Avionics and satellite design are primarily concerned with total ionizing dose and the operational lifetimes of parts and systems. In addition to avionics reliability, human-rated systems also need to contend with the biological impacts of the ionizing radiation environment on crew. \cite{Chancellor-2021} Mission profiles can dramatically affect the radiation environment depending on solar cycle, geomagnetic protection, orbital location, and proximity to a planetary body, each of which can act to either mitigate or enhance the radiation environment. Effects of the latter two are exemplified by the dose rates measured by the HERA detector during the Artemis I mission: passage through the Van Allen belts increased dose rates significantly while the dose rates from Galactic Cosmic Rays (GCR) dropped by roughly 30 percent as the vehicle passed nearest to the moon. \cite{George-2024,Stoffle-2023}

In order to provide crew with the necessary level of protection from both the short-term and long-term effects of space radiation, it is imperative that commercial providers understand the environments crew will experience and how their vehicle design and operation will affect (i.e., ameliorate or contribute to) the internal radiation environment. This must also be verified in-mission using monitoring capabilities selected to meet mission and environment needs. Throughout mission operations, these monitoring systems will provide alerting capability for crew and be used by ground control teams to evaluate and react to changes in the local radiation environment, a practice in the context of astronaut safety known as Immediate Dose Management.\cite{NCRP-142}

\subsection{Commercial Space Mission Paradigm}
In the short-term, commercial space missions will be dominated by the needs of the various government agencies providing both the infrastructure and funding to enable development of commercial capabilities. NASA is pursuing several ISS-related commercial opportunities including Private Astronaut Missions (PAMs), the Commercial Destination on ISS (CDISS) contract, and the planned Commercial LEO Destinations Program (CLDP) contracts.\cite{Zea-2024} \footnote{Recent NASA announcements have also used the terminology Commercial Destinations – Development and Demonstration Objectives, or C3DO, for the next phase of commercial development contracts.}

PAMs utilize the ISS as a route for commercial space participants to access LEO.  To date, NASA has awarded 4 PAM missions to Axiom Space, with several companies expressing interest in additional PAM opportunities. PAM providers secure launch opportunities, prepare mission operations teams, and train the commercial crew members to execute payload and mission operations objectives relevant to their clients. In the process of performing these missions, commercial partners develop infrastructure and experienced personnel capable of executing independent space operations which are relevant to the long-term development of a space economy.  

The CDISS contract was awarded to Axiom Space and will allow the first commercial module to dock with and operate on the ISS. Governed by SSP 50808 for ISS interface requirements, this contract serves as a way for ISS operations to transition from a governmental resource to a commercial platform.\cite{SSP-50808} The Axiom Space module berthed operations will provide a period of time prior to deorbit of the ISS to verify operational readiness and mission services capabilities.  Several other commercial providers secured related contracts to develop free-flying space station concepts in parallel with Axiom Space.

The government contracts associated with PAM, CDISS, and CLDP awards will underpin the maturation and launch of the first commercial space stations, opening the potential for significant advancements in both research and access to space previously reserved for government agencies or those partnered directly with them. Commercial platforms will drive the development of a global space economy by providing access to LEO, enhancing research and development efforts for both government and commercial endeavors spanning a range of scientific and industrial applications.  Pharmaceutical development, semiconductor fabrication, and orbital data center operations have been identified as potential early adopters which could benefit from commercial LEO platforms.  

\subsection{Space Radiation in Low Earth Orbit}
The LEO radiation environment is impacted by multiple phenomena acting on different timescales with both solar activity and the location of the spacecraft affecting the flux and energy spectra experienced by crew, payloads, and vehicle systems.  Ionizing radiation in LEO comes from three primary sources: Galactic Cosmic Rays (GCR), trapped particles, and Solar Particle Events (SPE).  Interaction of these primary sources with nearby planetary bodies, atmospheres, and the materials comprising the vehicle also result in secondary radiation in the form of protons, neutrons, and spallation fragments.  Each of these sources has a range of ions and energies of interest, and while those parameters overlap to some degree, covering the full scope of the measurement range presents challenges to monitoring within size and power limited environments.

The GCR background, which can be found throughout the LEO environment, contains a full range of high energy ion species from protons through iron and beyond.\cite{Simpson-1983} The solar wind modulates the GCR spectrum as solar activity moves from minimum to maximum, and the Earth’s geomagnetic field and atmosphere can further moderate lower energy components of the GCR spectrum depending on field strength at the vehicle location.  

The Van Allen Belts are protons and electrons that are trapped in a magnetic mirror configuration, precessing around the planet as they bounce between northern and southern mirror points.  The inner Van Allen Belt is composed primarily of protons, while the outer Van Allen Belt is primarily electrons.  The inner belt protons can impact crew doses depending on vehicle altitude and shielding.  Outer belt electrons are generally only a hazard for crew during spacewalks.  Since the geomagnetic field axis is both tilted and offset relative to the spin axis of the Earth, a region of the inner Van Allen Belt known as the South Atlantic Anomaly (SAA) is closer to the surface of the planet.  At LEO altitudes, this results in portions of the orbit experiencing an increase in proton energy and flux as vehicles pass deeper into the trapped proton regions centered over the southeastern coast of Brazil.

\begin{figure*}[t!]
\centering
\includegraphics[width=\textwidth]{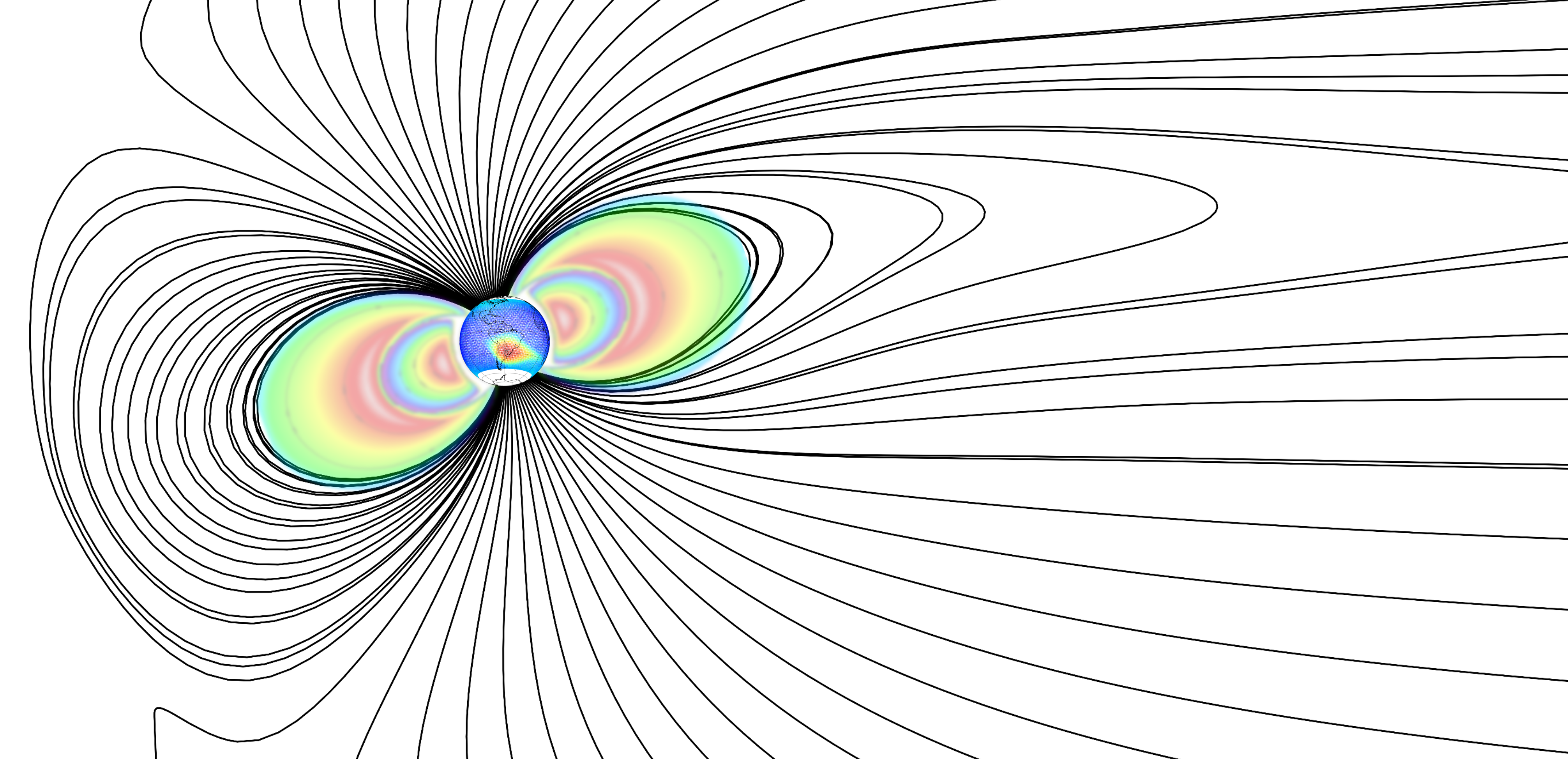}
\caption{Conceptual view of the near-Earth radiation environment showing dayside compression and nightside elongation of the geomagnetic field (T96 model) with a an overlay of trapped belt particle densities. Geomagnetic field variations and disturbances can affect the size and location of impact of ionizing radiation at higher latitudes. The South Atlantic Anomaly centered over the coast of Brazil (visible in dose rate data from the Axiom-4 mission at ISS altitudes) is an area of the Van Allen belts closer to the Earth’s surface with a consistently higher trapped proton flux relative to other locations in LEO.  Online tools such as SPENVIS and OLTARIS include radiation and geomagnetic field models with visualization options. \protect\cite{Hall-2012,OLTARIS-TP,Tsyganenko-2007}}
\label{fig:LEO_rad}
\end{figure*}

Not limited to impacts from the Van Allen Belts, the geomagnetic field has a significant impact on access of ionizing radiation to locations in LEO.  The dipole-like configuration of the geomagnetic field, shown conceptually in Fig. \ref{fig:LEO_rad}, results in an opening of magnetic field lines toward the poles, referred to as cusp regions.  The cusps, found at higher latitudes over North America and the Indian Ocean, act as a funnel for ionized particles to some extent, allowing increased access for ions relative to other locations in the orbit at similar altitudes. Disruptions in the geomagnetic field, such as those from Coronal Mass Ejection passage and the resulting geomagnetic storm periods, increase the area of effect of the cusp regions.  The widening of the cusps can increase dose rates during the orbit segments passing through these areas, especially during SPEs or EVAs.

SPEs are protons, electrons, and other solar fusion products accelerated by localized energy releases on the sun.  SPE energies and fluxes are highly variable and depend on the local event parameters and solar conditions.  Protons from SPEs can arrive at earth within tens of minutes of measurement of the X-ray signature for highly energetic events, with components of less energetic events arriving within hours.  Location of the energy release on the sun is also a factor in SPE flux and energy measured at LEO, with the inherent magnetic field of the solar wind plasma and coronal mass ejection shock fronts contributing to variations in SPE characteristics at Earth.\cite{Berger-2018}

Secondary radiation buildup from the primary radiation components interacting with the vehicle mass must also be considered as a source of radiation in LEO.  This will be discussed in the shielding analysis section later, but it is worth noting here that secondary protons, neutrons, and x-rays can contribute to the doses received by crew, yielding potentially significant impacts due to their moderated energies. \cite{DeWitt-2024,Restier-Verlet-2021,Kroupa-2023}

\subsection{Deterministic Effects Versus Stochastic Risks}
Biological impacts to humans from ionizing radiation can be grouped into two categories: deterministic effects and stochastic risks.  Deterministic effects are dependent on a threshold dose for the effect to be realized, and the severity of the effect scales with the radiation dose received.  Stochastic risks, on the other hand, do not have a dose threshold.  For stochastic risks, the probability of the effect occurring is related to the dose, while the severity of the effect does not scale relative to the received dose.\cite{Hall-2012}

Deterministic effects can be directly consequential for mission success and survivability.  These effects are associated with acute clinical symptoms related to large scale cell death and tissue degradation which are referred to generally as Acute Radiation Syndrome (ARS). If crew are incapacitated due to onset of symptoms associated with ARS, both crew health and mission success are at risk.  Short term radiation limits for spaceflight are set to avoid reaching scenarios where any impacts arise from acute radiation exposures.  Acute clinical effects can range from mild, such as blood composition changes, fatigue, and erythema, through severe, including nausea, diarrhea, bleeding, confusion, and, in extreme exposure cases, death.\cite{Hall-2012,IAEA-2020}  In LEO, the likelihood of exposures leading to even mild acute effects is extremely low and would require stacking of multiple worst-case scenarios to reach clinically observable impacts.

Ionizing radiation is one of the few hazards of space travel that have a lasting impact after crew return to Earth.  Stochastic risks from radiation are a long-term health concern, and understanding the incidence of such risks is the subject of ongoing research. Cancer is the primary concern, though central nervous system, cardiovascular, ocular, and neuro-cognitive impacts are also included in this category. Because of the long-term implications from space radiation exposures, ALARA principles play a central role in managing exposures for crew, with a mandate to maintain all space radiation exposures As Low As Reasonably Achievable. ALARA principles generally define "low" to mean as far below legal or operational dose limits as is reasonably achievable, while "reasonable" in this context is defined on a case-by-case basis considering industry norms and existing technology, along with economic and social factors. \cite{10CFR20-def,ISS-MORD}

\subsection{Terrestrial versus Space Radiation Protection Approaches}
Space environments add complexity to the standard terrestrial radiation protection principles of time, distance, and shielding. Terrestrially, exposure time is limited by worksite access, and time spent in high radiation areas is minimized through careful task planning to optimize efficiency. Distance is utilized as a radiation control by having workers retreat to low dose areas as task planning allows and by using long reach tools when handling source materials.  Shielding is relatively inexpensive and readily available for use as needed in the terrestrial environment. 

The radiation environment in space, in contrast, is ubiquitous and unavoidable. Astronauts are exposed to elevated levels of radiation from the time that they reach orbit until the time that they return to the surface of the planet.  Low exposure rates over a continuous mission period produce an accumulation of dose that can easily exceed terrestrial regulatory limits. In the space environment, shielding is an optimization problem, and vehicle design must consider the interaction of radiation with surrounding materials and the production of secondary radiation from interactions with vehicle structure and cargo.  Shielding approaches are also complicated due to the expense of putting mass in orbit, with high-Z (atomic number) materials increasing the prevalence of hadronic shower interactions that could further increase on-orbit doses.\cite{Kroupa-2023} Shielding optimization efforts tend to focus on areas where crew will spend a higher portion of their time, such as crew quarters and dining areas, and cargo stowage mass can provide temporary, relocatable shielding to augment existing structure.

\subsection{Current Regulatory Landscape for Commercial Space}
The current needs relating to mission success for commercial providers and government agencies are similar, though the two will diverge as the commercial market expands beyond governments as the primary customer. At present, ISS serves as a common mission design space for all parties, with a well-characterized environment backed by decades of radiation measurement and dosimetry experience.  US and International Partners have well defined regulatory regimes with respect to allowable radiation doses to govern crew exposure to space radiation.\cite{Shavers-2024} However, as government agencies shift focus toward exploration missions to the Moon and Mars, the level of risk acceptance is being re-evaluated and redefined to enable the expansion of human exploration across the Solar System.\cite{NAS-2021} Commercial space companies, meanwhile, in shouldering an increasing share of LEO destinations for both private and government spaceflight crews, are assessing and expanding their own risk management approaches to ensure commercial viability and incorporate lessons learned from the decades of missions that came before. 

There currently exists no regulatory statutory authority governing allowable radiation doses to non-government astronauts while in LEO. Government astronauts are subject to strict medical screening and selection requirements, leading to an assumption of health at mission selection.\cite{Castleberry-2022,Antunano-2022,Gray-2019,Stepanek-2019}  This is colloquially referred to as the "healthy astronaut" paradigm. An ever-increasing populational cross-section is pushing, and will continue to push, commercial providers to consider flying individuals that do not adhere to the “healthy astronaut” paradigm.  The radiosensitivity of, and long-term radiation health impacts to, such individuals due to lifestyle factors or medical histories well outside the traditional professional astronaut norm will require evaluation. Identification, acceptance, and management of radiation-related risks to an expanded population with access to LEO will also need to be addressed.

From a design standpoint, engineered controls used to limit radiation doses, such as dedicated shielding mass, come with nontrivial mass and volume penalties which translate directly into additional launch cost and/or reduced profitable payload volume.  Considering the lack of a formal regulatory driver requiring commercial entities to limit radiation exposures to crews while in orbital space, commercial providers will need to address the trade between increased mission doses and revenue impacts. Trades such as longer mission duration (and thus higher mission doses) versus increased launch costs to rotate crews or higher altitudes (and thus higher doses) to mitigate atmospheric drag versus orbital maneuvers costs are unavoidable operational decisions that will need to be addressed in ways that allow commercial providers to remain viable.\cite{NASA-STD-3001-v1,NASA-STD-3001-v2,FAA-2023} A healthy commercial space industry will not shy away from these difficult issues, but instead will promote conversation among authorities and engage proactively in the development of industry and federal regulation to govern commercial LEO activities.

Existing acute radiation dose limits are generally consistent across the many different governmental space agencies who routinely visit ISS, which also conform to standard terrestrial radiation safety regulations.\cite{Shavers-2024} These are expected to remain consistent into the future, as deterministic health impacts remain consistent across adult population subgroups regardless of sex or age. However, each space agency has a different approach to limiting stochastic cancer risks for their astronauts. Despite these differences, all take a conservative approach to balance long-term crew health impacts with mission needs, assuming a 20-year spaceflight career. For example, ESA uses a 1 Sievert career limit under the assumption of a 50 milliSievert yearly exposure over a 20 year career, while NASA has adopted a 600 milliSievert career limit associated with a 3 percent risk radiation-induced mortality for a 35 year-old female never-smoker astronaut.\cite{Shavers-2024}

The challenge for commercial spaceflight providers, in the absence of commercial precedent or regulatory drivers, is to determine an acceptable stochastic risk management approach that balances access to space for their customers and employees with a responsible minimization of cancer, central nervous system, cognitive, and cardiovascular health risks. Global radiation safety levels for the general public are limited to 1 milliSievert (1 mSv) excess dose annually, yet this would reflect only one or two days’ worth of exposure in LEO and would be generally spaceflight prohibitive. Examples vary in terms of parallel radiation risk management in the terrestrial aviation context which commercial space ventures could leverage. For example, in Europe accumulated radiation doses to commercial pilots, particularly due to increased cosmic radiation exposures during high-latitude and/or high-altitude flights, are treated and managed as occupational radiation exposures with occupational limits, whereas in the United States such exposures are considered natural background and are not monitored or managed at all.\cite{Scheibler-2022} Importantly, in neither case are doses received by commercial airline passengers regulated, limited, monitored, or managed. Career-based risk management approaches, as used by governmental astronaut programs and recommended by authoritative radiation bodies such as the US National Council on Radiation Protection and Measurements \cite{NCRP-142}, may not be as useful to commercial industry as they are for government agencies due to the fact that government astronauts have not historically changed employment between agencies. Furthermore, the selection process for government astronauts is highly competitive with a health-based component, whereas in the commercial spaceflight context neither of these aspects for crew selection can be assumed.  

One risk-management approach to which the commercial spaceflight industry could look is that used by the recreational diving industry. As a successfully self-regulating industry managing environmental hazards presenting a commensurate level of risk to those of spaceflight, recreational diving has embraced a universal, industry-standard training and education certification regime that scales with the technical complexity and risk of a given diving environment.\cite{Johansen-2013,Jonas-2013} This has resulted in the establishment of conformal ISO standards which diving certification, education, and training programs must meet. Similarly, space radiation risks may first be managed by ensuring a comprehensive space radiation education and training certification scheme whereby spaceflight participants are made aware of the hazards presented by the space radiation environment, educated in strategies that can be employed to minimize their dose over time (e.g., selecting loiter positions in well-shielded areas of a spacecraft, helping ensure that EVAs are not conducted during high-latitude portions of a spacecraft’s orbit, etc.), and informed by pre-flight projections and post-flight measurements of mission exposures and the associated health risks.

Further, instead of using the concept of the career dose as a risk-management approach, the commercial spaceflight industry could leverage the concept of a “surface interval,” or a “surface dwell time,” where crewmembers are allowed higher exposures during missions but then restricted from further spaceflights until the amortized dose across time is below a certain annual operational dose threshold, borrowing a strategy also employed by radiation workers under the purview of the US Nuclear Regulatory Commission called a “Planned Special Exposure.”\cite{10CFR20-PSE} Increased medical surveillance following such planned special exposures would also be prudent since early medical intervention can further reduce severity of any health impacts.

As an example, commercial astronauts may be limited to exposures of 50 milliSieverts (mSv) per year\footnote{50 mSv is the NRC annual occupational dose limit for total effective dose equivalent\protect\cite{10CFR20-limit}} averaged over 5 years, allowing both the responsible management of long-term risks and the flexibility required for a highly competitive and mobile workforce given the fiscal and operational complexities of spaceflight. Accordingly, if a crewmember were to fly on a mission resulting in an exposure of 200 milliSieverts of radiation dose, the crewmember would need to be restricted from additional spaceflights for the following four years to ensure their 5-year dose average remained at or below 50 milliSieverts, with regular medical check-ups throughout that time.  Actual limits using such an approach will need to be set based on a quantitative assessment of the associated risks and will be a topic of future work.

\section{Radiation Monitoring Needs for Commercial Space}
Returning to the discussion of LEO radiation environment, the monitoring hardware required to cover the full breadth of the environment of interest for both crew protection and payload science, while minimizing size and power requirements, presents an interesting challenge. No single measurement device meeting power, mass, and volume requirements for crewed missions is available to capture all information of interest because of the extreme breadth in energies and particle types that need to be measured for space radiation.  The local radiation field components range from relatively weak bremsstrahlung photons (e.g., x-rays) produced through interactions with local vehicle mass through highly energetic heavy ions in the galactic cosmic ray spectrum.  The challenge lies in selecting a set of instruments that can collectively provide the right mix of data to inform all mission needs in this highly diverse mixed-radiation field. NASA has addressed this through the use of multiple detectors, including tissue equivalent proportional counters, planar silicon telescopes, neutron scintillators, and more recently incorporating the Timepix detector into its monitoring solutions.\cite{Benton-2001, Zhou-2007, Stoffle-2015, Zeitlin-2023a}

The approach to monitoring can be separated into two related parameter spaces using existing technology.  The first is the spatial distribution of monitoring hardware throughout the vehicle to understand the environment variation across locations within the vehicle.  The second is the time resolution of the measurements needed to capture the temporal variation of the radiation field.  For example, a series of monitors that can provide insight into the dose rates at various locations in the vehicle at the same point in time during a solar particle event is a related, but separate problem from understanding how the radiation environment changes at a single location over the course of the vehicle orbit and relative to the time progression of the solar event across the vehicle trajectory. To address this, we break the discussion into four categories to cover the full range of monitoring needs: static module monitoring, stationary area monitoring, crew-worn monitoring, and survey monitoring.

\subsection{Module Monitoring}
Module-level radiation environment monitoring provides a long-term baseline for environment tracking and generates the minimal set of information necessary to evaluate crew and payload impacts from ionizing radiation.  For module monitoring, the need presented is one of consistency in monitoring location within the vehicle with telemetry of measurement data at a cadence that can differentiate between equatorial and peak South Atlantic Anomaly environments.  The minimum required quantities of interest are dose rates. While energy deposition spectra (such as Linear Energy Transfer) would be beneficial in generating dose equivalent values, dose rates in the LEO environment combined with knowledge of the vehicle construction and location can provide sufficient information to evaluate crew impacts.

Ideally, the chosen monitoring solution allows hard-mounting of hardware with on-orbit replacement capability.  Power and data connections that allow real-time transmission of environment data prior to crew arrival and during mission operations are also preferred, though data caching and periodic downlink would be adequate if vehicle limitations or mission parameters require this approach and other monitoring hardware is able to provide real-time telemetry while crew are on-board.  Independent of the transmission protocol, having data available for ground teams to evaluate the environment prior to crew arrival is critical to verify that the radiation environment meets protection levels without driving significant real-time mission modification and helps ensure mission success.  

\subsection{Area Monitoring}
The goal of the area monitoring solution is to locate and monitor key points of interest to characterize the full range of environments experienced by crew aboard the vehicle, including impacts resulting from changes in mass shielding distributions such as vehicle reconfigurations or changes in stowage mass. Area monitoring is more flexible with respect to location than module monitoring and is distributed within areas accessible to crew to evaluate the variations in radiation environment within the habitable volume of the vehicle.  The primary measurement of interest is dose rate, however, insight into the energy deposition spectra assists in differentiating between effects from thinly shielded areas versus secondary proton build up resulting from GCR interaction in local structures.

The area monitoring solution would ideally be small, low-power devices with the ability to be relocated to most locations within the space accessible to crew.  Such devices will be deployed in areas where crew will move and work, and so some effort should be made to optimize data collection paths such that nominal crew activities do not interfere with area monitor operation.  Area monitor location selection can include some trial-and-error components as an operational understanding is developed of crew and hardware interactions coupled with current vehicle configurations.

\subsection{Crew Dosimetry}
Personal monitoring methods for crew aboard a commercial vehicle can vary significantly depending on the mission parameters.  A small capsule in which crew are not able to move far from one another limits the variation between crewmember doses and so crew exposures can generally be quantified using area monitoring.  As the volume in which crew are free to move expands, so does the need for individual crew dose monitoring.  On a commercial space station, individual crew activities are expected to vary greatly between crewmembers, and individualized dose tracking will be necessary to adhere to exposure limits and/or regulations.  

The most straightforward personal monitoring solution are passive detectors such as the European Crew Personal Dosimeter (EuCPD) or the now-retired NASA Crew Passive Dosimeter (CPD).  Both combine thermo-luminescent dosimeters, optically stimulated dosimeters, and nuclear track detectors to cover the energy ranges of interest for crew dosimetry.  Passive dosimeters are limited to a single mission dose which is evaluated after hardware returns to Earth, and passive dosimeters require significant time for pre-flight preparation and post-flight analysis efforts.  The Pille detector system uses an on-orbit reader to get around the earth-based analysis limitation, but at the cost of the crew-time needed to complete the dosimeter retrieval and analysis, which is a high-value commodity in spaceflight.

Active personnel monitoring is a developing area, with several companies offering terrestrial active personal monitoring solutions.  Space agencies are also joining the effort with NASA development of the Crew Active Dosimeter based on Direct Ion Storage technology.  Active personal dosimetry is an excellent solution for in-space applications.  Active dosimetry provides time resolved data which can be coupled with active area monitoring data to rapidly identify and react to higher dose areas in a vehicle that may have gone unnoticed using passive dosimeters.  Active dosimeters also provide greater mission flexibility since the data transfer can occur rapidly in-mission, expanding the ability to apply ALARA principles and minimize impacts to crew.\cite{Straube-2010, Gaza-2023, Mathur-2001}

\subsection{Payload and Survey Monitoring}
Flexible monitoring to allow detailed evaluation of specific locations of interest, including payload locations, will also be required for commercial space vehicles.  Survey monitoring will require collection of time-resolved dose rates and energy deposition spectra with the ability to either deliver real-time data telemetry or store data locally and transmit the data at a later time. The time and energy resolution of the survey monitoring hardware is expected to match or exceed that of the module or area monitoring solutions, and it is expected that science payloads and in-space manufacturing efforts will desire a more in-depth understanding of the localized radiation environment than that necessary for operational monitoring efforts.

\section{Vehicle Shielding Analysis Approach}
Analysis of vehicle radiation shielding properties is an important part of vehicle design and is implemented as an iterative process.  Material selection, system configurations, and stowage planning can be used to minimize the need for dedicated shielding mass when designs take radiation protection for crew into consideration.  Such analysis also provides insight into expected crew doses for mission planning purposes with monitoring data used for analysis validation in-mission.

\begin{figure*}
\centering
\includegraphics[scale=0.9]{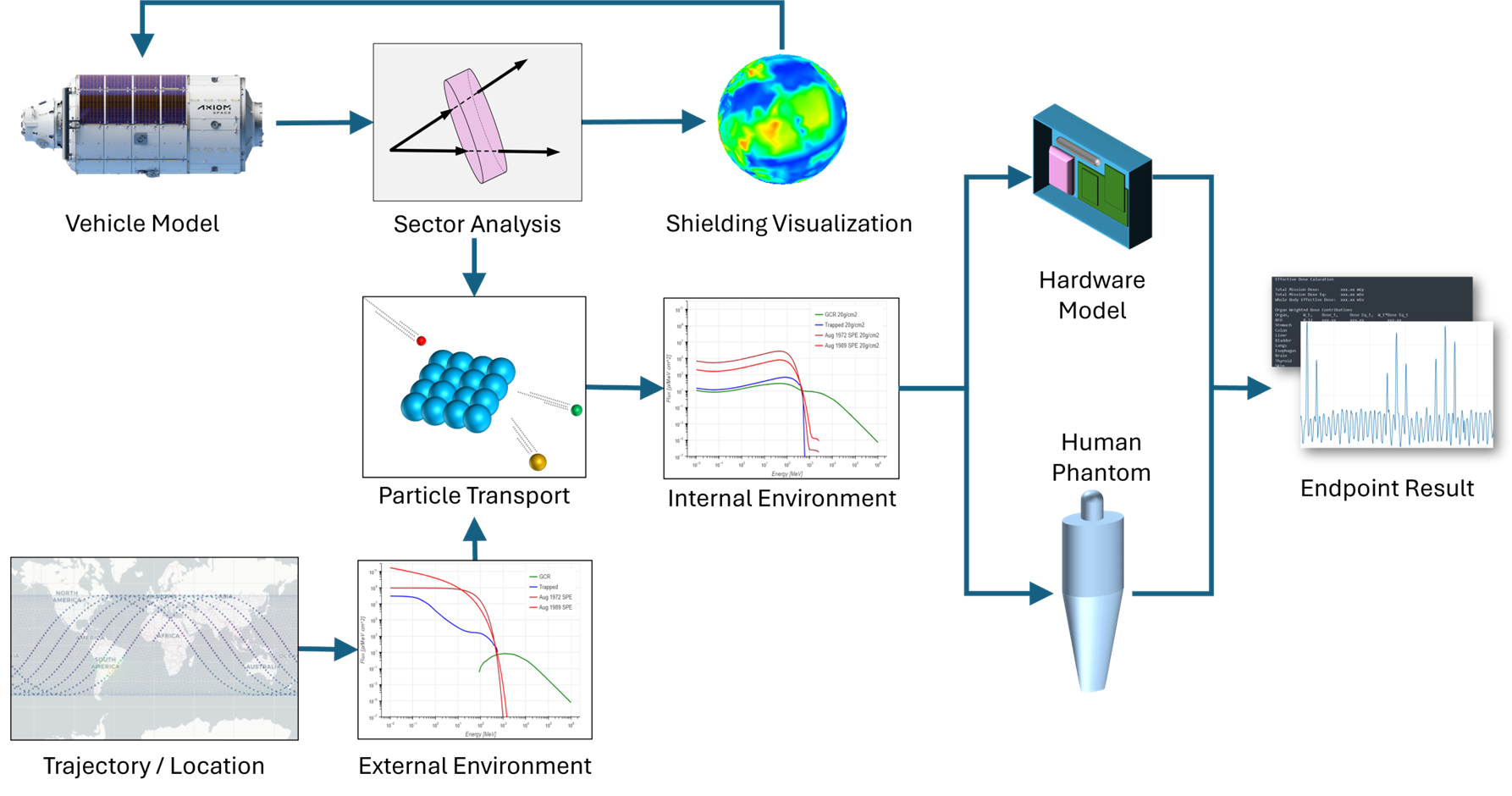}
\caption{The vehicle shielding analysis process begins with a vehicle model and vehicle location or external radiation environment definitions. The analysis endpoint is a mission dose result, or a time series of dose results for discrete trajectory points, based on the human or detector model used.  Intermediate products can be utilized for additional analysis, such as payload evaluations using internal radiation environment results or mass distribution visualizations to assist in understanding how vehicle mass can be augmented to increase crew protection.  SPENVIS and OLTARIS include environment models and visualization tools that can reduce analysis turnaround time.\protect\cite{OLTARIS-TP,Heynderickx-2004}}
\label{fig:vehicle_analysis}
\end{figure*}

Evaluating the distribution of mass and the resulting impacts on crew exposures in vehicle design is a multistep process as demonstrated in Fig. \ref{fig:vehicle_analysis}.  Beginning with a definition of the external radiation environment, the process uses a 3-dimensional model of the vehicle coupled with material property information to transport the external environment through the vehicle mass.  The transported internal vehicle spectrum can then be used to evaluate points of interest for instruments or payloads and dosimetric quantities for crew protection expected within the spacecraft.

\subsection{Environment Definition}
One of the first issues to consider in vehicle shielding analysis is the ionizing radiation environment at the orbital location of the spacecraft.  This can be defined as a summed environment for mission-level exposure evaluations, or it can be defined as a time-series of independent environments if one is interested in changes within mission segments or across specific orbits.  There are several tools available to assist with this process depending on the components and locations of interest including IRENE, CREME96, and BON2020\cite{Johnston-2014,Tylka-1997,Slaba-2020a} as well as integrated tools such as OLTARIS and SPENVIS\cite{OLTARIS-TP,Heynderickx-2004}. The output of these codes is not standardized, however, and all need to be interpreted and adapted to fit the input format for the selected transport layer used later in the process. 

\subsection{Vehicle Model Evaluation}
Determining the mass distribution of a vehicle structure, systems, and stowage is the primary purpose for the model evaluations, and vehicle model complexity will drive much of the workload in the overall analysis process.  Vehicle models can range from simple combinatorial geometries to extremely complex CAD models with hundreds of thousands of parts. Simplified models can be migrated between model formats with a minimum of overhead; however, this format migration becomes a much more arduous process as the part count and/or complexity of the models increase.  As a result, the selected model analysis approach and physics transport method may be limited by the design models used.

One method used for interrogating the models and generating part thickness information is ray casting (also referred to as sector analysis).  This technique defines the point of interest in the model and a distribution of directions relative to that point.  By using the selected point of interest as the origin and following the path of a selected ray in the distribution outward from the origin, the entry point, exit point, and part material details are obtained for all parts within that sector of the model.  Performing this process for each ray in the distribution results in a sampling of distances and part information that can be distilled into a set of material layers for each sector.\cite{Stoffle-2017}

Ray casting is useful for complex models because it limits the computational power required to handle the geometric model information during subsequent processing.  When computational power is not a concern, using models directly in Monte Carlo transport environments may prove to be a more useful approach than ray casting. Conversion of complex models is possible using several approaches, including stereolithographic (STL) file or STEP file conversion, voxelization and tessellation methods, or rebuilding parts and models directly within the native combinatorial geometry format.  Model file conversions, even with industry standard file types, can introduce model errors and data loss which can require significant effort to find and repair, especially with high-part-count or complex-geometry model assemblies.

For both ray casting and Monte Carlo approaches, the material information for each of the modeled parts must be included to allow the correct particle physics to be applied during radiation transport.  The different transport codes each treat material definition slightly differently, which also affects how the material associations are prepared for further analysis steps and limits cross-compatibility among analysis toolchains. 

\subsection{Radiation Transport}
While environment definition and vehicle model evaluation can occur independently, both must be complete before the radiation transport and endpoint evaluation can be performed.  Monte Carlo methods are widely used in radiation transport, though the computational requirements, especially for large and complex models, can easily overwhelm available hardware capabilities.\cite{Schetakis-2020}

Monte Carlo codes for radiation transport, such as PHITS and GEANT4, allow detailed input definitions for environment conditions, materials, and radiation source geometries.  The outputs can be extremely detailed depending on user needs, with high resolution tracking of interactions and secondary particle production fragments and the use of specific physics models to replicate processes of interest. While the results of Monte Carlo transport can be tailored to allow high-fidelity comparisons of models with measurement outcomes, computational power and runtimes can be a limiting factor as source and model complexities increase.\cite{Sato-2024,Agostinelli-2003}

Deterministic transport codes, such as HZETRN, offer a trade between computational requirements and accuracy of the physics used in transport, though recent efforts to incorporate updated physics libraries into the analytic codes have increased the capability of the approach.  For very large and complex models, such as a space station, deterministic codes offer a reasonable approach to evaluate the internal radiation environment at specific points of interest.\cite{Slaba-2020b}

\subsection{Endpoint Evaluation}
Once the internal radiation field has been determined, the endpoint of interest can be calculated either through analytical approaches or through additional particle transport steps.  Often, this endpoint is a dose rate or total dose, depending on how the initial spectrum and mission segment are defined.  Instrument comparisons tend to look at the dose in the detector material, and instrument configuration plays a role in the geometry definition. Conversion from dose in silicon (or other detector material) to dose in tissue can often be approximated using a multiplicative factor if required.\cite{Zeitlin-2023a}

More complicated response functions for biological systems are evaluated at the point of interest through characterization of doses at specific organs.  This can be accomplished either with inclusion of the biological systems (e.g. murine or human anatomical models) directly in the CAD model or by associating the point of interest in the vehicle model with a reference location in the biological model and mapping the impacts separately.\cite{Stabin-2006} For example, determining the local ion, energy, and flux spectra at the point of interest in a vehicle can allow those spectra to be used as input for anatomical models such as CAM-CAF or the more recent MAX-FAX, which provide dose deposition in the individual organs.\cite{Kramer-2003,Kramer-2004}  The organ doses are combined with organ-specific weighting factors to yield the tissue weighted dose response.  These can then be used to generate acute or stochastic risk evaluations.\cite{NCRP-142,Slaba-2010,Atwell-1994,NCRP-132}

\subsection{Shielding Evaluation}
The analysis process described thus far evaluates spacecraft shielding and endpoints of interest for a specific point in the vehicle.  While this is extremely useful for measurement comparisons at defined instrument locations or known crew dwell points (e.g. crew quarters), this process must be repeated multiple times across the internal volume of the vehicle to provide useful design feedback.  At minimum, the process is expected to be repeated for representative locations where crew will spend any significant amount of time such as crew quarters, meal preparation areas, or workstations.

The need for automation and efficiency in the general analysis process becomes evident as the scale of the model and size of the vehicle increase along with the need for analysis design repetition.  Relying on a manually generated model stack for each location, while functional, will end up limiting the capability of the process to provide accurate and timely information for design teams or during mission operations planning.

\subsection{Shielding Optimization} 
Optimization of vehicle shielding relies on a well-defined and consistent analysis process.  The ability to use model files as-generated by design teams directly in the analysis process provides the greatest efficiency since it eliminates the need for manual review and repair of converted geometry at for each design iteration.  The design feedback from radiation shielding analysis should be approached as a discussion with mission and vehicle design teams focused on balancing company, customer, and mission objectives with crew exposure minimization within the available trade space.  Such an approach provides designers with an efficient feedback method to iterate on the design and evaluate design change impacts to the internal radiation environment and endpoints of interest for crew, payload, or hardware related evaluations.  The iterative approach across vehicle and mission lifecycle minimizes impacts due to large scale design changes and normalizes expectations amongst design and operations teams.

\section{Radiation-related Mission Design Considerations}
Having discussed the general points of interest that will affect space endeavors with respect to radiation, there are several additional points of interest to consider.  While each of these overlap with previously discussed topics, it is worth revisiting these in the context of commercial space mission preparation and execution.  

\subsection{Orbital Location (Altitude and Inclination)}
The radiation environment in LEO is highly dependent on where the vehicle travels.  Vehicle altitude affects the atmospheric drag encountered, as well as how that drag changes with variations in space weather.  The altitude also determines how deep the vehicle penetrates into the trapped radiation belts, which directly impacts the proton and electron energy and flux ranges experienced by the vehicle.

Inclination of the trajectory also affects the radiation design considerations.  Low inclinations of roughly 28 degrees, such those used during the Space Shuttle Program, maximize the geomagnetic shielding and eliminate transits through the geomagnetic cusp regions where SPE impacts are greatest.  A higher inclination orbit, such as that of the ISS at 51.6 degrees, still takes advantage of the majority of the geomagnetic shielding available but must contend with 7 to 15 minute long passes through the cusp regions  (see Fig. \ref{fig:LEO_rad}), with these passes grouped into 8-9 hour periods as the orbit precession phases into alignment with the cusps.  Polar orbits will be even more exposed to SPE impacts as well GCR components near the poles.

\subsection{Solar Cycle and Solar Event Impacts}
The solar cycle spans roughly 11 years between solar minima.  As the sun progresses into solar maximum, the occurrence of active regions on the sun increases.  Active regions are locations of magnetic complexity that can produce solar flares, coronal mass ejections, and solar particle events.  The general increase in solar activity also increases the intensity of the solar wind.  The increase in solar wind results in a slight decrease in the GCR energy and flux at Earth as the solar wind interacts with and modulates the incoming GCR spectra. \cite{Berger-2020} 

Coronal mass ejections can impact the duration and intensity of event exposures in LEO depending on vehicle altitude and trajectory. These shock fronts in the solar wind can disrupt the geomagnetic field as they pass Earth, allowing higher fluxes of ions with a greater range of energies in the cusp regions than would be experienced during quiescent conditions.  While not a direct concern for activities inside a vehicle, the increased ion flux can impact crew doses in thinly shielded vehicles or during extravehicular activities (EVAs). \cite{NAS-2000}

SPEs are more likely to occur during solar maximum, but the intensity of the SPE is completely dependent on the individual event.  Even though SPEs may be more likely to occur during solar maximum, multiple large SPEs can, and have, occurred in succession during solar minimum.\cite{Narici-2018,Mewaldt-2008}

\subsection{Mission Duration and Crew Rotation Planning}
The design of the vehicle and the planned vehicle trajectory will define the radiation environment impacting crew.  Planning of the mission architecture should incorporate feedback from radiation environment evaluations.  Mission architectures and timelines can be adjusted to meet ALARA principles with an understanding of how the vehicle shielding, trajectory, and solar cycle will impact radiation exposures and crew health.  For commercial endeavors, the cadre of professional astronauts available to oversee station operations is expected to be a valuable resource, and crew rotation planning to minimize radiation health impacts should be a routine operational consideration to maximize use of this resource. 

The distinction between commercial-provider and commercial-customer crew (e.g. station staff vs. visiting scientist crew) adds a layer of complexity to crew rotation planning with respect to how crew dose is tracked and utilized.  Commercial customers will have differing approaches to lifetime radiation risk tolerance as well as differing regulatory requirements on dose tracking and career limits.  Commercial providers will face a challenge in ensuring their dose minimization approach and monitoring suite meets the range of needs that accompany such diversity.

\subsection{Real-Time Mission Operations Considerations}
Mission architectures cover long timelines and multiple launch events to achieve the overarching program goals, while individual mission planning focuses on the specific goals and structures needed for crewed operations. Feedback from mission operations teams is utilized during mission planning to account for current mission status and to address specific problem scenarios that may arise.  Space weather and radiation considerations are one of the scenarios that mission operations teams must address.

Space weather, as noted previously, is a highly dynamic environment. The solar cycle influences general GCR modulation, SPE likelihood, and solar wind trending with associated impacts to atmospheric drag.  Specific solar events, however, are a short-term mission concern, with impacts on the order of days to weeks in length.  This requires that commercial space providers maintain the ability to monitor, model, and respond to space weather events throughout the planning and operations process.  The NOAA Space Weather Prediction Center provides access to real-time space environment data and alerting, which is extremely useful for insight into potential operational impacts.\cite{Bain-2021} 

The preeminent real-time operations group supporting space weather monitoring and response for the ISS is the NASA Space Radiation Analysis Group (NASA SRAG).  Looking to the support provided by SRAG for ISS is an excellent model to build upon for commercial activities.  SRAG provides preflight environment and hardware training to crew and flight control team members which ensures an understanding of possible space weather impacts to mission operations.  Each ISS expedition has a radiation mission manager working with flight surgeons and crew to provide pre-mission exposure estimates and to support mission and EVA planning.  The group provides daily space weather situational awareness support to the ISS flight control team and continuous on-call contingency response support for any and all space weather events impacting mission operations.\cite{NRC-2006}

Crew responses to radiation events on-orbit are expected to be limited to shelter-in-place or de-orbit for extreme events.  For less significant event impacts, crew awareness of radiation levels and available shielding within the space station provide a way for crew to be proactive in their own radiation protection by reducing time spent in higher-exposure areas.  This is an area where a space weather support team with real-time monitoring data can provide value. Crew training before flight allows a general understanding of radiation and ALARA concepts.  Real-time data telemetry allows the space weather support team to communicate potential dose-reduction actions to the Flight Surgeons and Flight Directors, further optimizing crew responses on-orbit.

\subsection{Payload Specific Considerations}
Payload considerations relating to the ionizing radiation environment will be varied depending on the nature of the investigations or operations.  In all cases, the more insight into the composition of the ionizing radiation field that commercial providers can provide to payload customers, the more effective the payload planning and response can be to address radiation-related concerns or effects.  Survey instrumentation with the capability to be located at specified points of interest, or included in payload hardware architecture, will be key to meeting this need.  Survey monitoring, coupled with accurate vehicle design models and particle transport methods will provide confidence to commercial payload customers, both before and during missions, that the radiation environment is sufficiently characterized for their needs.

For example, semiconductor manufacturing relies on high purity materials with specific dopant concentrations, and the local ionizing radiation environment can introduce defects or small impurities into the manufacturing process.  Effective monitoring of the environment, including ions, energies, and fluxes at the payload location, will be critical to help payload operators evaluate the level of impact from radiation and mitigation strategies required. Pharmacological and biological investigations are also expected to have similar needs in understanding local radiation effects.

\subsection{A Comment on Non-Ionizing Radiation}
Non-Ionizing Radiation (NIR) is not typically included in discussions of ionizing radiation in space, but the two areas often overlap in operational scenarios and a brief comment on the topic is warranted. Non-ionizing radiation includes radio-frequencies, lasers, ultraviolet light, and other sources of radiation with energies that do not directly ionize matter. While damage mechanisms of NIR differ from those of ionizing radiation, NIR can still cause tissue damage and other health effects, often through localized heating of tissues or organs.  Unfiltered sunlight in orbit, for example, can quickly cause sunburns or ocular damage if protections are not in place. Both vehicle and payload designs must incorporate crew protections relating to NIR to ensure mission success, and commercial space providers will need competent personnel to evaluate and mitigate NIR mission impacts.\cite{OCHMO-2024,Flores-McLaughlin-2017}

\section{Summary and Outlook}
As commercial entities increase the cadence of human activities in space, the need to monitor, understand, and protect humans from space radiation becomes more critical, and the regulatory structure that develops in concert with commercial activities will affect the entire vehicle design and mission planning process. Mission impacts in the highly dynamic space radiation environment depend on both solar activity and vehicle trajectories, and evaluation of the vehicle structure, in combination with environment monitoring, can provide feedback for mission design and in-flight operational responses. A mix of detection methods will be necessary to characterize the large range of ions and energies in the space environment for both payloads and humans, and additional analysis is required to translate the measured in-situ field components into the full-spectrum of effects on the human system in the space radiation field.  In this regard, space radiation specialists will play a pivotal role in mission planning, real-time operational response, and subsequent analysis to track and communicate space radiation environment impacts on mission objectives and crew health.

\bibliography{Radiation_protection_for_commercial_space}

\end{document}